\documentclass[aip,jcp,reprint,article-title,amsmath,amssymb,floatfix]{revtex4-2}
\usepackage[utf8]{inputenc}
\usepackage[T1]{fontenc}
\usepackage{mathptmx}
\usepackage{graphicx,dcolumn,bm,booktabs}
\usepackage[version=4]{mhchem}
\usepackage{etoolbox}
\setcitestyle{super}

\makeatletter
\def\@email#1#2{%
 \endgroup
 \patchcmd{\titleblock@produce}
  {\frontmatter@RRAPformat}
  {\frontmatter@RRAPformat{\produce@RRAP{*#1\href{mailto:#2}{#2}}}\frontmatter@RRAPformat}
  {}{}
}%
\makeatother
\newcommand{\Eh}{E_{\mathrm h}}
\newcommand{\bohr}{a_0}

\begin{document}
\title{Systematic construction of numerical basis sets from radial moments of confined atoms}
\author{Zheng Pan}
\author{Rundong Zhao}
\email{rdzhao@buaa.edu.cn}
\affiliation{School of Physics, Beihang University, Beijing 100191, China}
\date{\today}
\begin{abstract}
We present a systematic hierarchy of numerical atom-centered orbital (NAO) basis sets constructed directly from confined atoms, without fitting to reference molecules or solids. In this construction, a smooth confining potential localizes the atomic orbitals within a finite cutoff radius determined by a single valence orbital-energy shift, while the confinement wall strength is automatically fixed by the smoothness required for numerical integration. At each basis level, the angular channels are filled first with bound atomic orbitals and then with radial moments of the outermost valence orbital (the highest-lying occupied orbital), which provide the radial and angular flexibility needed for chemical bonding. When the valence shell is radially diffuse, applying the same radial-moment construction to the underlying occupied shell of the same angular momentum supplies compact inner-valence polarization functions without introducing extra parameters. The method is implemented in our in-house all-electron density functional theory (DFT) package ASPIRES and validated across representative molecules and periodic solids. Benchmark tests on molecular atomization energies, crystal equations of state, and band structures show systematic basis-set convergence and agreement with established all-electron references.
\end{abstract}
\maketitle

\section{Introduction}\label{sec:intro}

Basis sets serve as the cornerstone of quantum chemistry research and first-principles software, directly governing both the accuracy and efficiency of solving the electronic-structure equations. Achieving high precision efficiently requires basis functions that combine strong spatial locality with sufficient radial and angular flexibility for chemical bonding. Among the representations developed to balance these demands, numerical atom-centered orbitals (NAOs), defined as products of tabulated radial functions on one-dimensional grids and atom-centered spherical harmonics, are particularly versatile.\cite{Delley1990,Koepernik1999,Soler2002,Ozaki2003,Blum2009} Since tabulated radial functions can follow exact atomic solutions near the nucleus while vanishing strictly beyond a finite cutoff radius, NAOs naturally capture rapid nodal oscillations in the core region while keeping the real-space overlap and Hamiltonian matrices sparse. These properties make NAOs well suited for simulating both isolated molecules and extended periodic solids.\cite{Delley1990,Koepernik1999,Blum2009,Larsen2009,Chen2010,Garcia2020,Zhao2021}

For isolated atoms, the occupied orbitals of a spherical atom already provide an accurate minimal basis. In molecules and solids, however, chemical bonding deforms the electron density both radially and angularly, requiring supplementary basis functions to provide additional variational flexibility. Unlike Gaussian-type orbitals, which can be systematically expanded through exponent-scaling rules\cite{Dunning1989,WoonDunning1993,Jensen2001,Jensen2014}, tabulated numerical orbitals lack analytic width parameters and must be constructed directly on a radial grid. Simply adding higher-energy unoccupied eigenstates of a confined atom is inefficient for this purpose, as these positive-energy states behave like particle-in-a-box modes spread out toward the outer confinement boundary at large radii rather than in the chemically active valence region. In established NAO frameworks, supplementary radial functions are therefore commonly obtained by optimizing confinement radii, split-valence potentials, or candidate orbital pools against total energies, dimer binding curves, or reference wave functions of representative molecules and solids.\cite{Junquera2001,Anglada2002,Ozaki2003,OzakiKino2004,Blum2009,Larsen2009,Chen2010,Lange2011,Corsetti2013,Lin2021} Complementary to these reference-optimized schemes, it is still attractive to explore a direct, atom-only construction that generates the entire basis hierarchy from a few transparent physical controls, leaving molecules and solids strictly as independent benchmarks.

In this work, we construct a systematic hierarchy of numerical atomic-orbital basis sets directly from confined atoms using radial moments. This construction is motivated by atomic multipole response theory:\cite{Sternheimer1954,Baroni2001,Artacho1999} under a common-energy closure approximation to the first-order Sternheimer equation, perturbing an occupied atomic orbital with an electric multipole field yields radial response functions proportional to powers of $r$ multiplying the unperturbed orbital. Guided by this picture, the basis hierarchy is controlled by three simple parameters that separately set the spatial range, boundary smoothness, and basis size. First, a uniform orbital-energy shift $\delta\epsilon$ of the outermost valence orbital determines the cutoff radius $r_c$ for each element, while an inner radius $r_i$ protects the deep core shells from the confining wall. Second, matching the smoothness of the multicenter integration weights fixes the endpoint exponent $\gamma$ and the confinement wall strength. Third, an integer level $k$ specifies how many radial functions are included in each angular channel: within each channel, these functions are taken first from bound negative-energy orbitals of the confined atom, and the rest are built from orthogonalized radial moments $r^q u_{\text{val}}$ of the outermost valence orbital. Since this moment sequence is defined algebraically for any integer $k$, the basis can be expanded systematically to higher angular momenta and larger virtual spaces as needed. Furthermore, when the outermost valence shell is radially diffuse due to inner nodal structure, applying the same leading-order moment rule to the underlying occupied shell of the same angular momentum (as exemplified by the $2p$ shell in third-period $p$-block elements) supplies compact inner-valence polarization functions without introducing extra parameters.

We implement this confined radial-moment basis scheme in our in-house all-electron density functional theory (DFT) package ASPIRES (\textit{Ab-initio Simulation Platform for Intelligent Research on Electronic Structures}). This article describes the basis-set formulation and its validation in ASPIRES, while a comprehensive overview of the software package will be presented separately. Although the radial-moment construction itself applies across the periodic table, we focus our benchmarks here on light elements ($Z \le 20$) in a clean nonrelativistic setting and include a scalar-relativistic study of elemental silver ($Z = 47$) to illustrate how the same scheme extends directly to heavier elements; a dedicated investigation of heavy-element basis sets, including semicore treatments and fully relativistic\cite{Wang2026PRB,WangZhao2026JPCL} spinor basis sets with spin-orbit coupling, will be reported in a separate work.

The remainder of this paper is organized as follows. Section~\ref{sec:construction} presents the formulation of the confined atomic orbitals, the valence radial-moment hierarchy, and the compact inner-valence polarization functions. Section~\ref{sec:computational} outlines the ASPIRES implementation and computational settings. Section~\ref{sec:periodic} reports the periodic solid-state benchmarks, including equations of state (EOS), band structures, third-period inner-valence polarization, overlap conditioning in dense solids, and scalar-relativistic calculations on silver. Section~\ref{sec:molecular} presents the molecular stabilization analysis and equal-size radial-family comparisons, and Sec.~\ref{sec:conclusions} summarizes our main conclusions.

\section{Basis construction}
\label{sec:construction}

\subsection{Confined atomic orbitals}\label{sec:confined-atoms}

Our starting point is a spherical all-electron atom confined within a sphere of cutoff radius $r_c$. Rather than cutting off the free-atom wave-function tails abruptly at $r_c$, we add a smooth confining potential $v_{\mathrm c}(r)$ that rises to infinity at the boundary, bringing each radial orbital and its leading derivatives smoothly to zero.\cite{Sankey1989,Koepernik1999,Junquera2001,Anglada2002,Blum2009,Chen2010} In atomic units, the nonrelativistic radial Kohn-Sham equation for an atomic orbital $\phi_{nlm}(\mathbf r)=u_{nl}(r)Y_{lm}(\hat{\mathbf r})/r$ is
\begin{equation}
 \left[-\frac12\frac{d^2}{dr^2}+\frac{l(l+1)}{2r^2}
       +v_{\mathrm{eff}}(r)+v_{\mathrm c}(r)\right]u_{nl}(r)
       =\varepsilon_{nl}u_{nl}(r),
 \label{eq:atom}
\end{equation}
where $v_{\mathrm{eff}}(r)$ is the spherical atomic effective potential, $Y_{lm}(\hat{\mathbf r})$ is a unit-normalized spherical harmonic, and the reduced radial function $u_{nl}(r)$ is normalized by $\int_0^{r_c}|u_{nl}(r)|^2\,dr=1$.

The confining potential vanishes inside an inner radius $r_i$ ($v_{\mathrm c}(r)=0$ for $r\leq r_i$) and diverges at $r_c$:
\begin{equation}
 v_{\mathrm c}(r)=V_0\exp\!\left[-\frac{r_c-r_i}{r-r_i}\right]
                    \left(\frac{r_c-r_i}{r_c-r}\right)^2,
 \qquad r_i<r<r_c,
 \label{eq:wall}
\end{equation}
with $u_{nl}(r) = 0$ enforced for $r \ge r_c$. At $r = r_i$, the essential singularity in the exponential factor ensures that $v_c(r)$ and all of its radial derivatives vanish continuously, leaving the atomic potential unaffected in the deep core region.

Instead of treating $r_c$ as a separate empirical parameter for each element, we determine $r_c$ across the periodic table from a single physical condition: raising the energy of the outermost valence orbital (the highest-lying occupied orbital) by a fixed shift $\delta\varepsilon$ relative to the free atom,\cite{Junquera2001,Anglada2002}
\begin{equation}
 \varepsilon_{\mathrm v}^{\mathrm{conf}}(r_c)
 -\varepsilon_{\mathrm v}^{\mathrm{free}}=\delta\varepsilon.
 \label{eq:shift}
\end{equation}
For a fixed atomic potential and inner radius $r_i$, increasing $r_c$ weakens the repulsive wall $v_{\mathrm c}(r)$ and lowers the confined orbital energies monotonically toward their free-atom values. Solving the self-consistent confined atom at the target shift $\delta\varepsilon$ therefore defines a unique cutoff radius $r_c$ that adapts naturally to the size of each element's valence shell.

The prefactor $V_0$ controls how rapidly the radial orbitals approach zero at the cutoff boundary. Writing the distance to the boundary as $x=r_c-r$ and requiring the radial function to vanish as $u_{nl}(r)\sim x^\gamma$ as $x\to 0^{+}$, the second derivative in the kinetic term gives $d^2(x^\gamma)/dr^2=\gamma(\gamma-1)x^{\gamma-2}$, while the confining potential behaves near $r_c$ as $v_{\mathrm c}(r)\simeq V_0e^{-1}(r_c-r_i)^2x^{-2}$. Requiring the leading $x^{\gamma-2}$ terms of the kinetic and potential operators in Eq.~\eqref{eq:atom} to cancel gives
\begin{equation}
 V_0=\frac{e\,\gamma(\gamma-1)}{2(r_c-r_i)^2}.
 \label{eq:strength}
\end{equation}
For multicenter integration partition weights with $s$ continuous derivatives, we choose $\gamma = s + 1$ so that the basis orbitals share the same order of smoothness at the cutoff boundary. With the $C^3$ partition functions of Stratmann \textit{et al.}\cite{Stratmann1996} ($s=3$), this choice gives $\gamma=4$ and $V_0=6e/(r_c-r_i)^2$. Every confined orbital and its first three radial derivatives therefore vanish at $r=r_c$, so setting the orbital to zero for $r\geq r_c$ introduces no discontinuity in the kinetic-energy integrand.

The inner radius $r_i$ prevents the confining wall from affecting the tightly bound core shells. We initialize $r_i$ at the outermost classical turning point of the designated core orbitals, evaluated from the free-atom effective potential plus the centrifugal term $l(l+1)/(2r^2)$. At each trial $r_i$, we solve the confined atom self-consistently and require the direct confinement integral for every core orbital $u_a$ to stay below a tight core-perturbation threshold $\tau_{\mathrm{core}}$ (set to $10^{-8}\,E_h$, where $E_h$ is the Hartree energy unit):
\begin{equation}
 \max_{a\in\mathrm{core}}\langle u_a|v_{\mathrm c}|u_a\rangle
       \leq\tau_{\mathrm{core}}.
 \label{eq:core}
\end{equation}
If Eq.~\eqref{eq:core} is not satisfied at the turning point, we move $r_i$ outward toward $r_c$ in small increments until Eq.~\eqref{eq:core} holds, and then re-solve the confined atom self-consistently (for atoms without core shells, such as H and He, we set $r_i=0$). By default, the designated core includes all filled shells below the outermost principal shell ($1s$ for C, N, and O; $1s$, $2s$, and $2p$ for Si). In heavier elements where an occupied $(n-1)d$, $(n-1)p$, or $4f$ semicore shell is extended enough that enforcing Eq.~\eqref{eq:core} on it would conflict with the valence shift condition in Eq.~\eqref{eq:shift} (such as Cu, Zn, Rb, Ag, Cd, In, Cs, Ba, Yb, Au, Hg, Tl, Fr, Ra, and Ac), we restrict the protected core designation to shells whose principal quantum number is at least two below the outermost shell, while treating the extended semicore shells as valence orbitals in the basis. In this way, all elements share the same three universal parameters: $\delta\varepsilon$, $\tau_{\mathrm{core}}$, and $\gamma$. Table~\ref{tab:construction} lists the resulting confinement parameters and basis sizes for H, C, N, and O; the corresponding parameters for the fifteen elements of the periodic benchmarks are given in Table~S1 of the supplementary material.

\begin{table}[t]
\centering
\caption{Confinement parameters and spatial basis-set sizes per atom at levels 1 ($N_1$) and 2 ($N_2$) for H, C, N, and O, generated using the PW92 functional with $\delta\epsilon = 10^{-2}\,E_h$ (272.114 meV), $\tau_{\text{core}} = 10^{-8}\,E_h$, and $\gamma = 4$. Radii are in Bohr ($a_0$) and wall strengths $V_0$ in Hartree ($E_h$).}
\label{tab:construction}
\begingroup\small
\setlength{\tabcolsep}{4pt}
\begin{tabular*}{\columnwidth}{@{\extracolsep{\fill}} cccccc @{}}
\toprule
Atom & $N_1$ & $N_2$ & $r_i/\bohr$ & $r_c/\bohr$ & $V_0/\Eh$ \\
\midrule
H & 5 & 14 & 0.0000 & 10.1352 & 0.15877 \\
C & 14 & 30 & 0.3534 & 10.9242 & 0.14596 \\
N & 14 & 30 & 0.3005 & 10.0135 & 0.17288 \\
O & 14 & 30 & 0.2614 & 9.2874 & 0.20020 \\
\bottomrule
\end{tabular*}
\endgroup
\end{table}

\subsection{Radial moments and angular hierarchy}\label{sec:radial-moments}

The occupied orbitals of the confined atom provide a natural minimal basis, but describing chemical bonds requires additional functions that allow the valence orbitals to change their radial shape and angular character. As noted in Sec.~\ref{sec:intro}, simply taking higher-energy unoccupied eigenstates of Eq.~\eqref{eq:atom} does not serve this purpose well, because positive-energy eigenstates are confined mainly by the outer wall at $r_c$ and place their radial weight too far from the bonding region.

To obtain physically localized radial functions from the atom itself, we adopt first-order atomic multipole response theory.\cite{Sternheimer1954,Baroni2001,Artacho1999} When an occupied atomic orbital $\phi_{ilm}(\mathbf r)=u_i(r)Y_{lm}(\hat{\mathbf r})/r$ is perturbed by a weak electric $2^L$-pole potential proportional to $r^L Y_{LM}(\hat{\mathbf r})$, angular-momentum coupling connects channel $l$ to target channels $l'$ satisfying $|l-L|\leq l'\leq l+L$ with $l+L+l'$ even. At fixed atomic potential, the radial part of the first-order wave-function response $\delta u_{i,l'}$ in channel $l'$ satisfies the projected Sternheimer equation,\cite{Sternheimer1954,Baroni2001}
\begin{equation}
 (h_{l'}-\varepsilon_i)\,\delta u_{i,l'}=-Q_{l'}r^Lu_i,
 \label{eq:sternheimer}
\end{equation}
where $h_{l'}$ is the radial Kohn-Sham operator in channel $l'$ and $Q_{l'}$ projects out the occupied states already present in that channel. Under the common-energy closure (Uns\"old) approximation, replacing the excitation operator $h_{l'}-\varepsilon_i$ by a constant effective energy denominator gives the normalized first-order response direction
\begin{equation}
 u^{\mathrm{resp}}_{i,L}=\mathcal N Q_{l'}r^Lu_i,
 \label{eq:response}
\end{equation}
where the constant energy denominator is absorbed into the normalization factor $\mathcal N$. Equation~\eqref{eq:response} shows that the radial moments $r^L u_i$ of an occupied orbital provide the natural radial shapes for atomic polarization and radial deformation.

To build a systematic basis hierarchy, we take the outermost valence orbital as the parent valence orbital, with reduced radial function $u_{\mathrm{val}}$ and angular momentum $l_{\mathrm{val}}$. In a target angular channel $l'$, the $j$th additional radial function is constructed from the valence radial-moment seed $r^{q_j}u_{\mathrm{val}}$ with exponent
\begin{equation}
 q_j=\max(1,|l'-l_{\mathrm{val}}|)+j-1,\qquad j=1,2,\ldots .
 \label{eq:moment-power}
\end{equation}
The starting power $q_1=\max(1,|l'-l_{\mathrm{val}}|)$ follows from two simple physical considerations. First, by angular-momentum selection rules, coupling the parent orbital of angular momentum $l_{\mathrm{val}}$ to a different channel $l'\ne l_{\mathrm{val}}$ requires a multipole field of minimum rank $L_{\min}=|l'-l_{\mathrm{val}}|$. For example, a dipole field ($L=1$) cannot couple a $p$ orbital ($l_{\mathrm{val}}=1$) directly to an $f$ channel ($l'=3$); the lowest allowed rank is a quadrupole ($L=2$), which gives the radial factor $r^2u_{\mathrm{val}}$. Within the parent channel itself ($l'=l_{\mathrm{val}}$), a constant factor $r^0$ would simply recover $u_{\mathrm{val}}$, so the radial sequence starts at $q_1=1$ ($ru_{\mathrm{val}}$). Second, near the nucleus ($r\to 0$), a regular nonrelativistic reduced radial wave function in channel $l'$ behaves as $r^{l'+1}$ because of the centrifugal barrier $l'(l'+1)/(2r^2)$. Since $u_{\mathrm{val}}(r)\sim r^{l_{\mathrm{val}}+1}$ near the origin, constructing a function in a higher angular channel $l'>l_{\mathrm{val}}$ requires multiplying $u_{\mathrm{val}}$ by at least $r^{l'-l_{\mathrm{val}}}$ to reach the correct $r^{l'+1}$ near-nuclear behavior (for instance, $r^2u_{2p}\sim r^4$ for a regular reduced $f$ function). Higher terms ($j>1$) increase the power of $r$ one by one to add radial flexibility across the valence region; since these functions serve as variational basis functions rather than individual multipole perturbations, they do not need to follow the two-step multipole parity rule. Within each angular channel $l'$, each radial-moment function is orthogonalized against the functions already present in that channel and normalized on the radial grid.

An integer basis level $k\geq 1$ sets both the highest angular momentum and the number of radial functions $N_l(k)$ in each angular channel $l$:
\begin{equation}
 \begin{split}
 N_l(k)&=n_{\mathrm{occ}}(l)+k,\quad l\leq l_{\mathrm v},\\
 N_{l_{\mathrm v}+j}(k)&=k-j+1,\quad 1\leq j\leq k,
 \end{split}
 \label{eq:counts}
\end{equation}
where $l_{\mathrm v}$ is the largest angular momentum among the occupied atomic shells and $n_{\mathrm{occ}}(l)$ is the number of occupied radial shells in channel $l$. Each radial function in channel $l$ gives $2l+1$ spatial functions, for a total of $N_{\mathrm{bas}}=\sum_l(2l+1)N_l(k)$ spatial basis functions per atom. In each channel, the $N_l(k)$ radial functions are taken first from bound negative-energy orbitals of the confined atom and supplemented by the orthogonalized valence radial moments of Eq.~\eqref{eq:moment-power}. Under Eq.~\eqref{eq:counts}, levels 1 and 2 give $2s1p$ (5 functions) and $3s2p1d$ (14 functions) for H, $3s2p1d$ (14) and $4s3p2d1f$ (30) for C, N, and O, $4s2p1d$ (15) and $5s3p2d1f$ (31) for Na and Mg, and $4s3p1d$ (18) and $5s4p2d1f$ (34) for Al-Cl.

The same moment construction also accepts relativistic atomic orbitals as input: in our calculations on silver (Sec.~\ref{sec:silver}), the confined atomic orbitals are generated under the scalar zeroth-order regular approximation (ZORA),\cite{vanLenthe1993} and the additional $s$, $d$, and $f$ functions are built directly from radial moments of the scalar-ZORA $5s$ parent valence orbital.

\subsection{Inner-valence polarization functions}\label{sec:core-moments}

Valence radial moments describe polarization in the outer bonding region well, but multiplying by powers of $r$ shifts radial weight outward toward the cutoff radius. When the parent valence orbital is nodeless, as in the $2p$ shell of second-period $p$-block atoms (B-F), it is already compact and its radial moments remain well localized in the bonding region. Whenever the parent valence orbital possesses inner radial nodes, however, it extends much farther from the nucleus; since every polarization function placed in channels $l' > l_v$ by Eq.~\eqref{eq:counts} is built from this diffuse valence orbital, the inner valence region can be left insufficiently polarized. Taking third-period silicon at level 2 as an example, the $3p$-derived $d$ functions ($ru_{3p}$ and $r^2u_{3p}$) have mean radii $\langle r \rangle = 3.71$ and $4.57\,a_0$, and the $f$ function ($r^2u_{3p}$) has $\langle r \rangle = 4.67\,a_0$.

To provide compact angular polarization in the inner valence region without adding empirical parameters, we apply the same lowest-order radial-moment rule to the inner occupied orbital $u_{\mathrm{in}}$ immediately below the parent valence orbital in the same angular channel (such as $2p$ for Al-Cl, $2s$ for Na and Mg, or $3s$ for K). In each polarization channel $l'>l_{\mathrm v}$ present at level $k$, we add one compact inner-valence polarization function generated from the seed
\begin{equation}
 h_{l'}=r^{\max(1,|l'-l_{\mathrm{val}}|)}u_{\mathrm{in}},
 \label{eq:core-moment}
\end{equation}
orthogonalized against all functions already present in channel $l'$ and normalized on the radial grid. This seed has the same form as Eq.~\eqref{eq:moment-power} for $j=1$, introduces no new parameter, and vanishes as $(r_c-r)^4$ at the cutoff. With this addition, silicon gains one compact $d$ shell from $ru_{2p}$ at level 1 (increasing the basis from 18 to 23 functions) and both $ru_{2p}$ ($d$) and $r^2u_{2p}$ ($f$) shells at level 2 (increasing the basis from 34 to 46 functions). Atoms whose parent valence orbital is nodeless (such as H, He, and second-period elements) have no underlying occupied shell in the same angular channel, so their basis hierarchy is unchanged.

Since the inner orbital $u_{\mathrm{in}}$ lies much closer to the nucleus than $u_{\mathrm{val}}$, the resulting inner-valence polarization functions cover a radial region that is almost orthogonal to the valence radial moments. For silicon, the normalized $d$ seed $ru_{2p}$ has a mean radius of $0.83\bohr$, and $93.9\%$ of its squared norm lies outside the span of the two level-2 valence $d$ functions; the $f$ seed $r^2u_{2p}$ has a mean radius of $1.15\bohr$, with $98.1\%$ of its squared norm outside the existing valence $f$ function. Across Al-Cl, $92.9$-$94.6\%$ of the squared norm of $ru_{2p}$ lies outside the level-2 valence $d$ space (Table~S3), showing that these inner-shell-derived functions provide inner-valence angular flexibility that valence radial moments alone cannot represent.

\section{Computational details}\label{sec:computational}

All basis-set generations and electronic-structure calculations in this work are performed with ASPIRES, our in-house DFT code package built on a Python/C++ architecture with automatic differentiation support. For molecules and periodic solids, ASPIRES treats core and valence electrons on an equal footing in an all-electron framework, expanding the Kohn-Sham orbitals\cite{HohenbergKohn1964,KohnSham1965} in NAOs. The package supports nonrelativistic, scalar-relativistic, and fully relativistic calculations.

The atomic solver generates the confined radial functions and tabulates them together with their radial derivatives on logarithmic grids; the same tables are used directly for nuclei-centered orbitals in molecules and Bloch sums in crystals. Because every basis function vanishes smoothly beyond its cutoff radius $r_c$, only overlapping atom pairs contribute to the real-space Hamiltonian and overlap matrices. Multicenter integrals are evaluated on partitioned atom-centered grids with smooth cell weights,\cite{Becke1988,Stratmann1996,Havu2009} the Hartree potential is expanded in atom-centered multipoles, and the generalized Kohn-Sham eigenvalue problem is solved in the nonorthogonal basis.

Unless noted otherwise, the basis sets are generated from spin-restricted spherical atoms with the PW92 local-density functional\cite{PerdewWang1992,PerdewWang2018} using the universal confinement parameters $\delta\varepsilon=10^{-2}\Eh$ (272.114~meV), $\tau_{\mathrm{core}}=10^{-8}\Eh$, and $\gamma=4$. For third-period and neighboring elements (Mg-K), level-2 basis sets augmented with compact inner-valence polarization functions (Sec.~\ref{sec:core-moments}) are generated with the same confinement parameters (Tables~S1 and~S4). While the radial-moment construction itself applies across the periodic table, relativistic basis-set design for heavy elements involves additional considerations (such as semicore shell designations, shell-dependent relativistic contraction, and four-component spinor basis construction with spin-orbit coupling\cite{Zhao2021,Wang2026PRB}) that merit a dedicated systematic study. Here we therefore focus our systematic benchmarks on light elements ($Z\leq 20$) in a nonrelativistic setting, and include a scalar-relativistic ZORA\cite{vanLenthe1993} study of silver ($Z=47$) to illustrate the extension to heavier atoms and crystals.

For the periodic EOS, the same atomic basis sets are used directly in PBE\cite{Perdew1996} calculations to test cross-functional transferability. We fit the computed electronic free energies across sampled cell volumes to a third-order Birch-Murnaghan EOS\cite{Birch1947} and compare the equilibrium volume $V_0$, bulk modulus $B_0$, and pressure derivative $B_0'$ against the all-electron WIEN2k/FLEUR PBE reference averages of Bosoni \textit{et al.}\cite{Bosoni2024} In addition to the relative deviations $\delta V_0$ and $\delta B_0$, we report the $\Delta$ gauge,\cite{Lejaeghere2016} defined as the root-mean-square (RMS) energy difference per atom between the aligned Birch-Murnaghan curves over a $\pm6\%$ volume window around their mean equilibrium volume. Fixed-geometry band structures are compared against all-electron PySCF\cite{Sun2018} (cc-pVDZ\cite{Dunning1989,WoonDunning1993}) and FHI-aims\cite{Blum2009} (tiers 1 and 2) calculations (numerical grid settings and crystal geometries for the periodic benchmarks are given in Secs.~1 and~2 of the supplementary material).

For the molecular benchmarks, we evaluate PW92 total and atomization energies at fixed experimental geometries for \ce{H2}, \ce{CO}, \ce{N2}, triplet \ce{O2}, \ce{H2O}, \ce{CH4}, and \ce{CO2} (detailed geometries and total energies are given in Sec.~3 of the supplementary material). For a molecule $M$ containing $n_A$ atoms of element $A$, the atomization energy at basis level $k$ is defined from the internal energies $E_k$ as
\begin{equation}
 D_k(M)=\sum_A n_AE_k(A)-E_k(M).
 \label{eq:atomization}
\end{equation}
Denoting the total-energy lowering from level 1 to level 2 for species $X$ by $G_X=E_1(X)-E_2(X)$, the net change in atomization energy between the two levels is
\begin{equation}
 \Delta D(M)=D_2(M)-D_1(M)=G_M-\sum_A n_AG_A,
 \label{eq:binding-increment}
\end{equation}
which separates the stabilization of the molecule ($G_M$) from that of the separated constituent atoms ($\sum_A n_A G_A$).

To test how the radial shape of the supplementary functions affects molecular bonding at fixed basis size and cutoff radius, we also compare our level-2 radial-moment basis (denoted M) against four equal-size atomic control families (E, U, S, and V) selected from an eight-moment candidate pool per channel while keeping the level-1 basis fixed. Motivated by atomic electric-field response spaces\cite{Horn2015} and polarization-energy optimization,\cite{Laikov2019} family E chooses radial directions that maximize the second-order atomic perturbation energy recovered under external and induced multipole fields (on an unconfined hydrogen atom, one E-selected $p$ function reproduces the exact static dipole polarizability of $4.5\bohr^3$, compared with $4.0\bohr^3$ for a single closure moment $ru_{1s}$). Family U takes the leading singular vector ($L^2$-norm compression) of the solved multipole Sternheimer responses, family S retains the leading solved Sternheimer response orthogonal to the level-1 space, and family V selects the lowest virtual eigenfunction of the projected atomic Hamiltonian. All five families share the same cutoff radii and angular counts ($3s2p1d$, 14 functions for H; $4s3p2d1f$, 30 functions for C, N, and O). In practical calculations, near-linearly dependent basis combinations can be removed easily by standard canonical orthogonalization (overlap eigenvalue thresholding).\cite{Lehtola2019} Here, to compare all five radial families at strictly identical basis sizes $N_{\rm bas}$, we retain all functions without pruning; molecules whose smallest unpruned overlap eigenvalue falls below a reference homonuclear-dimer threshold are excluded prior to SCF.

\section{Periodic benchmarks}
\label{sec:periodic}

\subsection{Equations of state and bands}
\label{sec:eos-bands}

We first examine the performance of the radial-moment hierarchy for EOS of periodic solids. Table~\ref{tab:eos} compares our PBE results at levels 1 and 2 against the all-electron WIEN2k/FLEUR reference values of Bosoni \textit{et al.}\cite{Bosoni2024} At level 1, each atom carries only 14-18 spatial functions and a single polarization shell. With this minimal polarization space unable to fully describe bond compression, all six solids exhibit overestimated equilibrium volumes and underestimated bulk moduli. Moving to level 2 largely removes these errors for second-period and alkaline-earth crystals (diamond C, rock-salt MgO, and fcc Mg), bringing equilibrium volumes within 0.34\% of the all-electron references, bulk moduli within 0.7\%, and $\Delta$ below 1.8 meV/atom. Level 2 therefore provides a reliable working basis for structural properties.

\begin{figure*}[t]
\centering
\includegraphics[width=\textwidth]{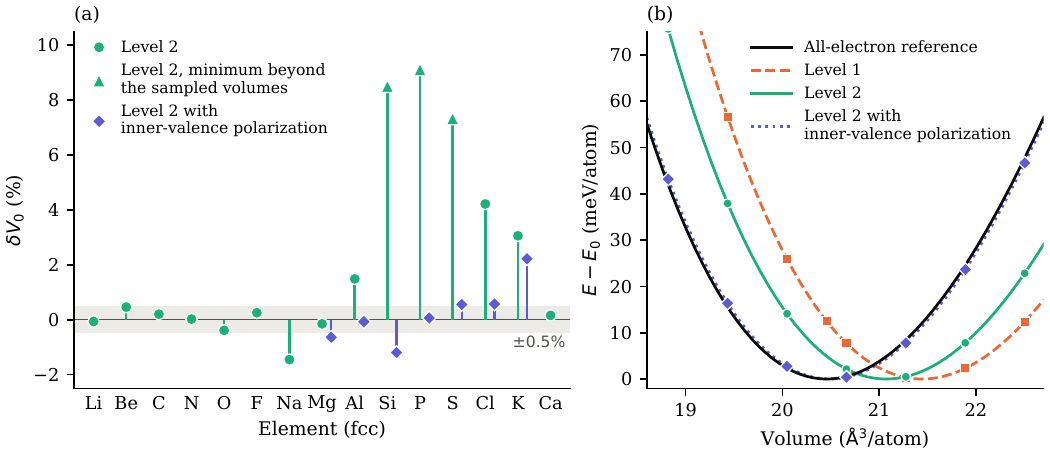}
\caption{(a) Relative equilibrium volume errors $\delta V_0$ at level 2 for fifteen elemental fcc crystals across periods 2-4 compared against the all-electron PBE reference.\cite{Bosoni2024} The shaded gray band marks $\pm0.5\%$. Triangles mark fcc Si, P, and S at unaugmented level 2, whose fitted minima lie above the largest sampled volume ($1.06V_{\mathrm{ref}}$). (b) Equation-of-state curves of diamond Si at levels 1 and 2, each referenced to its own minimum; symbols denote computed free energies and lines denote third-order Birch-Murnaghan fits. Filled diamonds in both panels show level 2 augmented with the compact $2p$-derived $d$ and $f$ inner-valence polarization functions of Sec.~\ref{sec:third-row}.}
\label{fig:eos}
\end{figure*}

\begin{table}[t]
\centering
\caption{Equations of state at the first two basis levels compared against the all-electron PBE reference.\cite{Bosoni2024} $N_{\rm bas}$ denotes the number of spatial basis functions per primitive cell; $V_0$ is in \AA$^3$/atom, $B_0$ in GPa, $\delta V_0$ and $\delta B_0$ in percent, and $\Delta$ in meV/atom. The crystal structures are diamond (C, Si), rock-salt (MgO), fcc (Mg, Al), and bcc (Na), without inner-valence polarization functions. $^{a}$For unaugmented level-2 fcc Al, see the left block of Table~\ref{tab:core-sourced} and Table~S2.}
\label{tab:eos}
\begingroup\small
\setlength{\tabcolsep}{2pt}
\begin{tabular*}{\columnwidth}{@{\extracolsep{\fill}} llccccccc @{}}
\toprule
Solid & Level & $N_{\rm bas}$ & $V_0$ & $\delta V_0$ & $B_0$ & $\delta B_0$ & $B_0'$ & $\Delta$\\
\midrule
C & 1 & 28 & 5.733 & $+$0.66 & 425.9 & $-$1.7 & 3.62 & 3.48\\
 & 2 & 60 & 5.715 & $+$0.34 & 430.2 & $-$0.7 & 3.63 & 1.79\\
 & Ref. & & 5.696 & & 433.4 & & 3.71 & \\
\addlinespace
MgO & 1 & 29 & 9.978 & $+$3.68 & 141.4 & $-$5.1 & 3.95 & 11.13\\
 & 2 & 61 & 9.651 & $+$0.27 & 148.4 & $-$0.4 & 4.06 & 0.85\\
 & Ref. & & 9.625 & & 149.0 & & 4.09 & \\
\addlinespace
Mg & 1 & 15 & 23.483 & $+$1.55 & 34.3 & $-$2.5 & 3.91 & 2.69\\
 & 2 & 31 & 23.119 & $-$0.03 & 35.3 & $+$0.6 & 3.96 & 0.05\\
 & Ref. & & 23.125 & & 35.1 & & 4.00 & \\
\addlinespace
Na & 1 & 15 & 37.323 & $+$0.83 & 7.7 & $-$1.2 & 3.69 & 0.51\\
 & 2 & 31 & 36.685 & $-$0.89 & 7.5 & $-$3.1 & 3.09 & 0.57\\
 & Ref. & & 37.015 & & 7.8 & & 3.69 & \\
\addlinespace
Si & 1 & 36 & 21.442 & $+$4.81 & 81.8 & $-$7.6 & 4.06 & 18.13\\
 & 2 & 68 & 21.071 & $+$3.00 & 83.7 & $-$5.4 & 3.93 & 11.40\\
 & Ref. & & 20.457 & & 88.5 & & 4.31 & \\
\addlinespace
Al & 1 & 18 & 17.435 & $+$5.70 & 69.5 & $-$10.4 & 4.62 & 14.99\\
 & 2$^{a}$ & \multicolumn{7}{l}{See Table~\ref{tab:core-sourced} and Table~S2}\\
 & Ref. & & 16.495 & & 77.5 & & 4.62 & \\
\bottomrule
\end{tabular*}
\endgroup
\end{table}

For soft metals such as bcc Na, the very small bulk modulus ($B_0 = 7.8$ GPa) leads to a shallow energy-volume curve. Consequently, sub-meV energy differences naturally cause noticeable relative shifts in $V_0$, $B_0$, and $B_0'$, while $\Delta$ remains deceptively small ($\sim 0.5\text{-}0.6$ meV/atom); direct volume and modulus comparisons are therefore more informative than $\Delta$ alone for compressible metals.

Figure~\ref{fig:eos}(a) extends the level-2 comparison across fifteen elemental fcc crystals from Li to Ca (Table~S2). For all six second-period crystals examined (Li, Be, C, N, O, and F) as well as Mg and Ca, the standard level-2 basis reproduces the reference equilibrium volumes with $|\delta V_0|\leq 0.46\%$, $\Delta\leq 0.96$~meV/atom, and bulk moduli within $4.1\%$. The alkali metals Na and K show moderate volume deviations of $-1.45\%$ and $+3.06\%$. In contrast, the third-period $p$-block elements show a clear, systematic volume overestimation at level 2: fcc Al and Cl overestimate the reference volume by $+1.49\%$ and $+4.22\%$, while fcc Si, P, and S overestimate the volume by more than $+6\%$. We examine the origin of this behavior in Sec.~\ref{sec:third-row}.

\begin{figure*}[t]
\centering
\includegraphics[width=\textwidth]{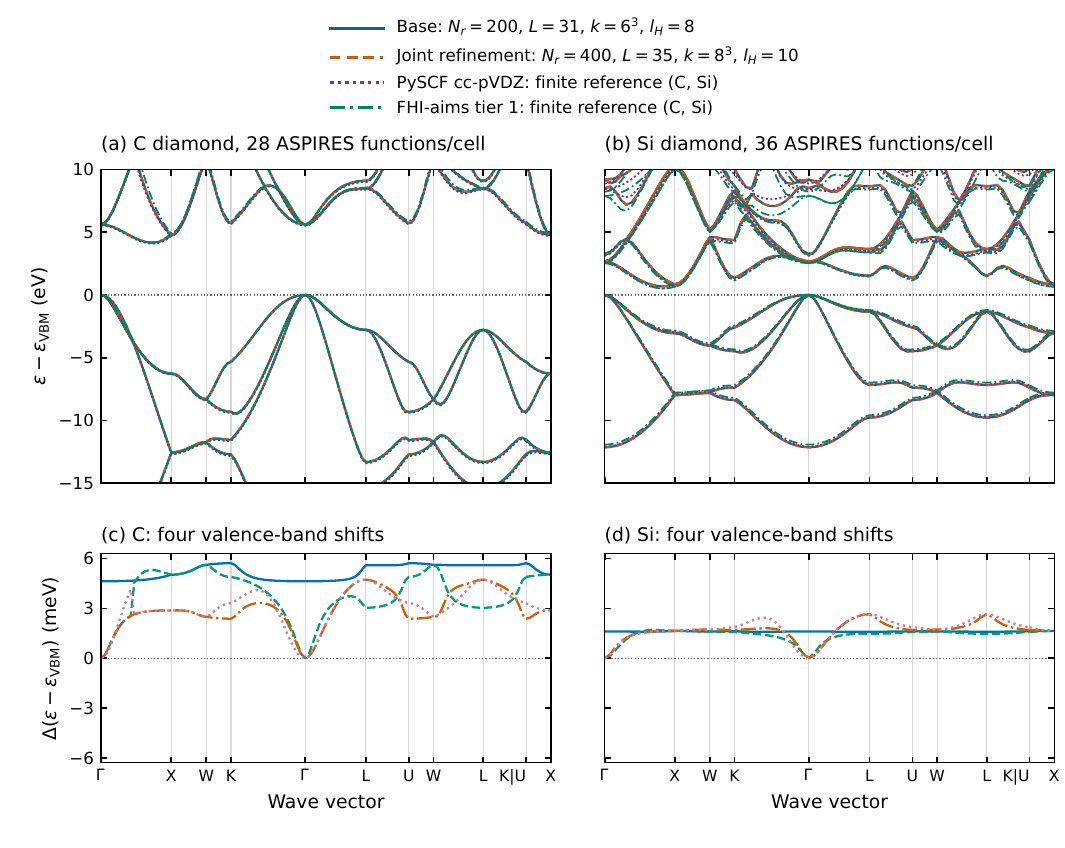}
\caption{Band structures of (a) diamond C at $a=3.567$~\AA\ and (b) diamond Si at $a=5.431$~\AA\ computed with 28 and 36 level-1 ASPIRES basis functions per primitive cell, respectively. Solid blue and dashed orange curves show base and jointly refined ASPIRES spectra; dotted purple and dash-dotted green curves show all-electron PySCF cc-pVDZ and FHI-aims tier-1 references. All calculations use nonrelativistic, spin-restricted PW92 at $k_{\rm B}T=27.2114$~meV aligned to each spectrum's valence-band maximum. Joint refinement increases the ASPIRES settings from 200 to 400 radial shells per atom, Lebedev degree 31 to 35, $\mathbf k$-mesh $6\times6\times6$ to $8\times8\times8$, and Hartree multipole order 8 to 10. Panels (c) and (d) show the refined-minus-base shifts for the four occupied valence bands.}
\label{fig:periodic}
\end{figure*}

At fixed crystal geometry, the first-level basis already describes valence band dispersion well. Figure~\ref{fig:periodic} compares the level-1 PW92 band structures of diamond C (28 functions/cell) and diamond Si (36 functions/cell) with all-electron PySCF (cc-pVDZ) and FHI-aims (tier 1) calculations (additional comparisons including FHI-aims tier 2 across C, Si, SiC, BN, and AlP are given in Sec.~2 of the supplementary material). Because these fixed-geometry band tests use only the unaugmented level-1 basis without inner-valence polarization functions (matching the single-$d$ polarization count of cc-pVDZ), the ASPIRES valence bands agree closely with FHI-aims in second-period diamond C and zincblende BN (path-averaged mean absolute differences of 22 and 13~meV against tier 1) and with PySCF cc-pVDZ in third-period Si and AlP (41 and 35~meV), whereas the larger 0.13-0.28~eV deviation from FHI-aims in Si, AlP, and SiC reflects the diffuse nature of the unaugmented $3p$-derived level-1 $d$ moment prior to adding the compact inner-valence polarization functions of Sec.~\ref{sec:third-row}. Jointly refining the ASPIRES integration grid, $k$-mesh, and Hartree multipole order shifts the four valence bands by only $3.77$~meV on average ($5.73$~meV maximum) in C and $1.61$~meV on average ($2.65$~meV maximum) in Si [Figs.~\ref{fig:periodic}(c) and~\ref{fig:periodic}(d)], confirming that numerical grid errors are much smaller than the basis differences between codes.

\subsection{Inner-valence polarization in third-period solids}
\label{sec:third-row}

As shown in Table~\ref{tab:eos} and Fig.~\ref{fig:eos}(b), the equilibrium volume of diamond Si remains too large at level 2. Expanding the basis from level 1 to level 2 removes only 38\% of the level-1 volume error in diamond Si (compared with 93\% in MgO), leaving substantial deviations in $V_0$, $B_0$, and $\Delta$ (Table~\ref{tab:eos}). Since carbon and silicon have the same $2d1f$ polarization count at level 2, this difference reflects the radial extent of their parent valence orbitals rather than the number of polarization functions: unlike the compact, nodeless $2p$ shell of carbon, silicon's nodal $3p$ shell yields valence moments too diffuse to polarize the inner valence region, whereas the $2p$-derived functions of Eq.~\eqref{eq:core-moment} remain compact and nearly orthogonal to the valence polarization space (Sec.~\ref{sec:core-moments}).

Adding one compact $2p$-derived inner-valence polarization shell in each polarization channel of silicon at level 2 ($ru_{2p}$ in $d$ and $r^2u_{2p}$ in $f$, raising the basis size from 34 to 46 functions/atom) resolves the volume overestimation [Fig.~\ref{fig:eos}(b) and Table~\ref{tab:core-sourced}]. The volume error of diamond Si drops from $+3.00\%$ to $+0.16\%$, $\Delta$ decreases from 11.40 to 0.57~meV/atom, and the bulk-modulus error improves from $-5.4\%$ to $-0.2\%$.

\begin{table}[t]
\centering
\caption{Level-2 equations of state without and with compact inner-valence polarization functions compared against the all-electron PBE reference.\cite{Bosoni2024} $N_{\rm bas}$ counts spatial functions per primitive cell; $\delta V_0$ is in percent and $\Delta$ in meV/atom. $^{a}$Fitted minimum lies above the largest sampled volume ($1.06V_{\mathrm{ref}}$).}
\label{tab:core-sourced}
\begingroup\small
\setlength{\tabcolsep}{1.8pt}
\begin{tabular*}{\columnwidth}{@{\extracolsep{\fill}}lccc@{\hspace{0.8em}}ccc}
\toprule
 & \multicolumn{3}{c}{Level 2} & \multicolumn{3}{c}{Inner-valence polarization}\\
\cmidrule(lr){2-4}\cmidrule(lr){5-7}
Solid & $N_{\rm bas}$ & $\delta V_0$ & $\Delta$ & $N_{\rm bas}$ & $\delta V_0$ & $\Delta$\\
\midrule
Mg (fcc) & 31 & $-$0.15 & 0.27 & 43 & $-$0.64 & 1.16\\
Al (fcc) & 34 & $+$1.49 & 3.99 & 46 & $-$0.07 & 0.31\\
Si (fcc) & 34 & $+$8.51$^{a}$ & 20.42 & 46 & $-$1.19 & 3.15\\
P (fcc) & 34 & $+$9.12$^{a}$ & 26.56 & 46 & $+$0.06 & 0.14\\
S (fcc) & 34 & $+$7.33$^{a}$ & 19.98 & 46 & $+$0.55 & 1.44\\
Cl (fcc) & 34 & $+$4.22 & 5.82 & 46 & $+$0.57 & 0.74\\
K (fcc) & 35 & $+$3.06 & 1.82 & 47 & $+$2.22 & 1.24\\
\addlinespace
Si (diamond) & 68 & $+$3.00 & 11.40 & 92 & $+$0.16 & 0.57\\
\bottomrule
\end{tabular*}
\endgroup
\end{table}

To verify that this improvement comes from the compact radial shape of the $2p$-derived functions rather than simply from enlarging the basis to 46 functions per atom, we compare the $2p$-augmented basis with an equal-size 46-function silicon basis in which the added $d$ and $f$ shells are built instead from the next valence moment $r^3u_{3p}$. After orthogonalization to the 34-function level-2 space, the normalized $2p$-derived $d$ and $f$ functions remain localized at mean radii of $0.86$ and $1.18\bohr$, whereas the $r^3u_{3p}$ additions have mean radii of $5.10$ and $5.23\bohr$, with mutual radial overlaps of only $0.22$ and $0.24$. Higher moments of the diffuse $3p$ shell therefore cannot substitute for compact inner-valence polarization.

Applying the same $2p$-derived inner-valence polarization functions across the fcc crystals brings all five third-period $p$-block elements (Al, Si, P, S, and Cl) to within $1.19\%$ of the all-electron reference volumes [Fig.~\ref{fig:eos}(a) and Table~\ref{tab:core-sourced}]. In particular, $\Delta$ drops below $1.5$ meV/atom for fcc Al, P, S, and Cl, and to $3.15$ meV/atom for fcc Si. In contrast, for Mg and K, where the underlying occupied shell is an inner $s$ orbital ($2s$ or $3s$) requiring higher powers ($r^2 u_{\mathrm{in}}$ and $r^3 u_{\mathrm{in}}$) to reach the $d$ and $f$ channels, $s$-derived inner-shell functions provide little additional gain. Among the light elements benchmarked here, compact inner-valence polarization functions are therefore most effective for the third-period $p$-block elements Al-Cl, exemplifying the general case of a diffuse nodal valence shell backed by a compact inner shell of the same angular momentum.

\begin{figure*}[!t]
\centering
\includegraphics[width=\textwidth]{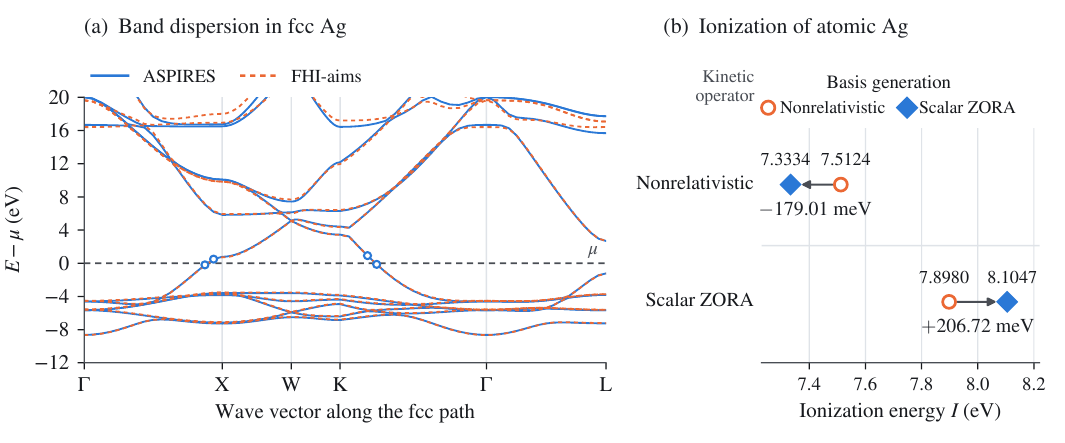}
\caption{Energy band dispersion of fcc Ag and first ionization energy of atomic Ag computed with the 40-function level-1 scalar-ZORA radial-moment basis.
(a) Scalar-relativistic PW92 band structure of fcc Ag at $a=4.09$~\AA\ without spin-orbit coupling, referenced to the self-consistent Fermi level $\mu$ (horizontal dashed line). Self-consistency uses a $4\times4\times4$ $\mathbf k$-mesh at $k_{\rm B}T=0.05$~eV, and bands are evaluated along an 81-point high-symmetry path. Solid blue curves denote the 40-function ASPIRES calculation (unscaled scalar ZORA); dashed orange curves denote the 49-function FHI-aims reference calculation (atomic ZORA). Open circles highlight the metallic Fermi-level crossings along $\Gamma$--X and K--$\Gamma$.
(b) Atomic PW92 ionization energies $I=E(\ce{Ag+})-E(\mathrm{Ag})$ evaluated on an 800-shell radial grid under fixed nonrelativistic (top row) and scalar-ZORA (bottom row) kinetic operators. Open circles denote the 40-function nonrelativistically generated basis and filled diamonds denote the 40-function scalar-ZORA basis; arrows indicate the signed shift upon switching from the nonrelativistic to the scalar-ZORA basis.}
\label{fig:silver-atom}
\end{figure*}

\subsection{Overlap conditioning in dense solids}\label{sec:overlap-conditioning}

In dense covalent crystals such as diamond, radial moments centered on neighboring atoms overlap appreciably across the unit cell. On a $6\times6\times6$ $k$-mesh at $a=3.567$~\AA, the unpruned 60-function level-2 Bloch overlap matrix of diamond C has a smallest eigenvalue of $\lambda_{\min}(S)=2.33\times10^{-6}$.

To test whether one should reduce this multi-center overlap by shortening the radial range of the moments while keeping the occupied orbitals unchanged, we perform a controlled localization test in diamond C. Before orthogonalization, we multiply the radial-moment seeds by a smooth short-range envelope set by the RMS radius $r_0$ of the confined $2p$ valence orbital:
\begin{equation}
 g(r)=\left[\max\!\left(1-\frac{r^2}{r_0^2},0\right)\right]^4,\qquad
 r_0^2 = \int_0^{r_c} r^2 \vert{}u_{2p}(r)\vert{}^2\,dr,
 \label{eq:local-envelope}
\end{equation}
so that $g(r)$ and its first three derivatives vanish at $r_0$. Orthogonalization within each channel uses the $g$-weighted radial inner product $\int_0^{r_c} g(r) u_a(r) u_b(r)\,dr$ so that subtracting earlier functions does not restore a tail beyond $r_0$.

Applying $g(r)$ to all radial moments in the 60-function basis (including the level-1 moments) improves the overlap conditioning (raising $\lambda_{\min}(S)$ to $0.151$), but causes a large energy penalty: the PW92 total energy rises to $504.7$~meV/atom above that of the unmodified 28-function level-1 basis, and the four valence bands shift by $172.3$~meV on average (up to $733.4$~meV). Conversely, keeping the unmodified 28-function level-1 basis fixed and applying $g(r)$ only to the level-2 moment additions ($r^2u_{2p}$ in the $s$, $p$, $d$, and $f$ channels) lowers the total energy by only $22.49$~meV/atom. By comparison, keeping the unmodified full-range level-2 basis across the diamond PBE equation of state lowers the free energy by 105.5-114.2~meV/atom relative to level 1 and converges smoothly in 7 SCF iterations at every volume without pruning. Shortening the radial moments is therefore unnecessary for numerical stability and harmful to bonding energetics; keeping their full confinement range $r_c$ is essential in periodic solids.

\subsection{Scalar-relativistic basis sets: application to silver}
\label{sec:silver}

To show that the radial-moment construction also works directly with relativistic atomic orbitals for heavier elements, we construct a level-1 scalar-relativistic basis set for silver ($Z=47$) from confined atomic orbitals generated under the scalar-ZORA approximation.\cite{vanLenthe1993} Following Eq.~\eqref{eq:counts}, the level-1 Ag basis contains 40 spatial functions ($5s4p3d1f$), where the additional $s$, $d$, and $f$ radial functions are built from radial moments of the confined scalar-ZORA $5s$ parent valence orbital (Fig.~S6 in the supplementary material plots the radial probability densities of the $5s$ orbital and its projected $d$ moment $r^2u_{5s}$). We use the same 40-function radial table in both fcc Ag and atomic Ag without crystal-specific adjustments.

Figure~\ref{fig:silver-atom}(a) compares the scalar-relativistic PW92 band structure of fcc Ag at $a=4.09$~\AA\ from ASPIRES (40 functions per atom, unscaled scalar ZORA with the neutral free-atom potential) with an independent all-electron FHI-aims calculation using its standard tight Ag basis set (49 functions per atom, atomic ZORA).\cite{Blum2009} Across the occupied $4d$ valence bands and the dispersive $5s$-derived conduction band crossing the Fermi level $\mu$ (bands 19-24), the 40-function ASPIRES bands agree closely with the 49-function FHI-aims reference: relative to each code's Fermi level, the RMS energy difference across these six bands is $60.6$~meV (maximum $79.7$~meV), and both calculations give the same metallic Fermi-level crossings along $\Gamma$--X and K--$\Gamma$. Higher unoccupied bands (bands 25-29, extending up to 20 eV above $\mu$) show larger differences (343 meV RMS), as high-lying virtual states are inherently more sensitive to the specific virtual basis construction and ZORA potential conventions.

In the isolated atom, comparing the 40-function scalar-ZORA basis ($r_c=12.6172\bohr$) with an equal-size nonrelativistically generated Ag basis ($r_c=13.0276\bohr$) illustrates why the basis functions should be generated consistently under the relativistic Hamiltonian [Fig.~\ref{fig:silver-atom}(b)]. We evaluate the first ionization energy $I=E(\ce{Ag+})-E(\mathrm{Ag})$ from spin-restricted PW92 internal energies under both nonrelativistic and scalar-ZORA kinetic operators, using the same basis for the neutral atom and the cation. Since scalar relativity contracts the $5s$ valence shell, the scalar-ZORA basis matches the relativistic density much better: under the scalar-ZORA kinetic operator, switching from the nonrelativistic basis to the scalar-ZORA basis increases the ionization energy by $+206.72$~meV (from $7.8980$ to $8.1047$~eV), whereas under the nonrelativistic kinetic operator the same switch decreases $I$ by $-179.01$~meV (with radial grid refinement from 400 to 800 shells changing these shifts by less than $0.03$~meV). These results show that the radial-moment scheme transfers scalar-relativistic orbital contraction cleanly to both atomic ionization and metallic bands.

\section{Molecular benchmarks}\label{sec:molecular}

\subsection{Molecular and atomic stabilization}

We next examine how the radial-moment hierarchy describes molecular bonding and how it compares with alternative atomic radial-selection schemes at fixed basis size. For H, C, N, and O, the common orbital-energy shift $\delta\epsilon$ contracts $r_c$ smoothly across C, N, and O as the $2p$ shell tightens, while keeping $r_c$ virtually identical between levels 1 and 2 (Table~\ref{tab:construction}). Comparing levels 1 and 2 therefore isolates the effect of adding higher radial moments and angular channels at fixed spatial range.

\begin{figure}[t]
\includegraphics[width=\columnwidth]{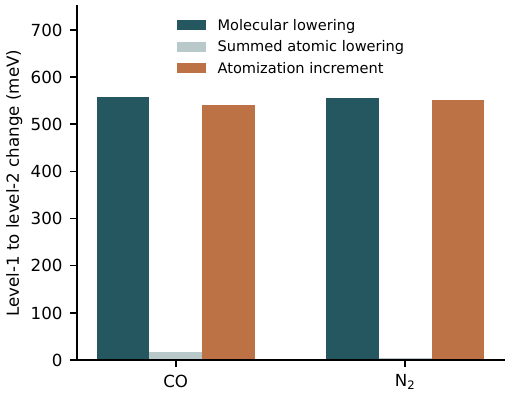}
\caption{Energy stabilization of \ce{CO} and \ce{N2} upon expanding the basis from level 1 (28 spatial functions) to level 2 (60 spatial functions). The molecular energy lowering $G_M$, summed atomic energy lowering $\sum_A n_AG_A$, and atomization-energy increment $\Delta D=D_2-D_1$ are evaluated from PW92 internal energies at bond lengths $r_{\rm CO}=2.1322\bohr$ and $r_{\rm NN}=2.0740\bohr$.}
\label{fig:response}
\end{figure}

Decomposing the atomization-energy change through Eq.~\eqref{eq:binding-increment} shows that the level-2 radial moments lower molecular energies far more strongly than isolated-atom energies (Fig.~\ref{fig:response} and Table~\ref{tab:binding}). Expanding the CO and $\text{N}_2$ bases from level 1 to level 2 lowers their molecular total energies by $G_M = 558$ and $555$ meV, respectively, whereas the summed energies of the separated atoms drop by only $17$ and $4$ meV (Table~S7). Consequently, the atomization energies increase by over $540$ meV (Table~\ref{tab:binding}), with grid-refinement errors remaining below $0.004$ meV. This sharp contrast confirms that the level-1 basis already describes the isolated atoms accurately, so the added radial moments act almost exclusively to capture chemical-bonding polarization and charge rearrangement rather than to correct atomic errors. In Table IV, level-2 $\text{H}_2\text{O}$ is omitted because its smallest unpruned overlap eigenvalue falls slightly below our pre-SCF dimer threshold (Sec.~\ref{sec:computational}); we retain unpruned bases here strictly to match basis dimensions in the equal-size comparisons below, whereas standard canonical orthogonalization converges level-2 water routinely.

\begin{table}[t]
\centering
\caption{Two-level PW92 atomization energies $D_1$ and $D_2$ and increments $\Delta D=D_2-D_1$ (in meV) at fixed molecular geometries (Sec.~3 of the supplementary material). $N_1$ and $N_2$ denote the number of molecular spatial basis functions at levels 1 and 2. Under the unpruned equal-size protocol, the 58-function level-2 \ce{H2O} space falls below the pre-SCF homonuclear-dimer overlap threshold and is marked by a dash.}
\label{tab:binding}
\begingroup\small
\setlength{\tabcolsep}{4pt}
\begin{tabular*}{\columnwidth}{@{\extracolsep{\fill}} lccccc @{}}
\toprule
Molecule & $N_1$ & $N_2$ & $D_1$ & $D_2$ & $\Delta D$ \\
\midrule
CO & 28 & 60 & 12382.902 & 12924.385 & 541.484 \\
\ce{N2} & 28 & 60 & 10828.188 & 11379.024 & 550.836 \\
\ce{H2O} & 24 & 58 & 11071.018 & --- & --- \\
\bottomrule
\end{tabular*}
\endgroup
\end{table}

\subsection{Equal-size radial comparisons}

\begin{figure*}[t]
\includegraphics[width=\textwidth]{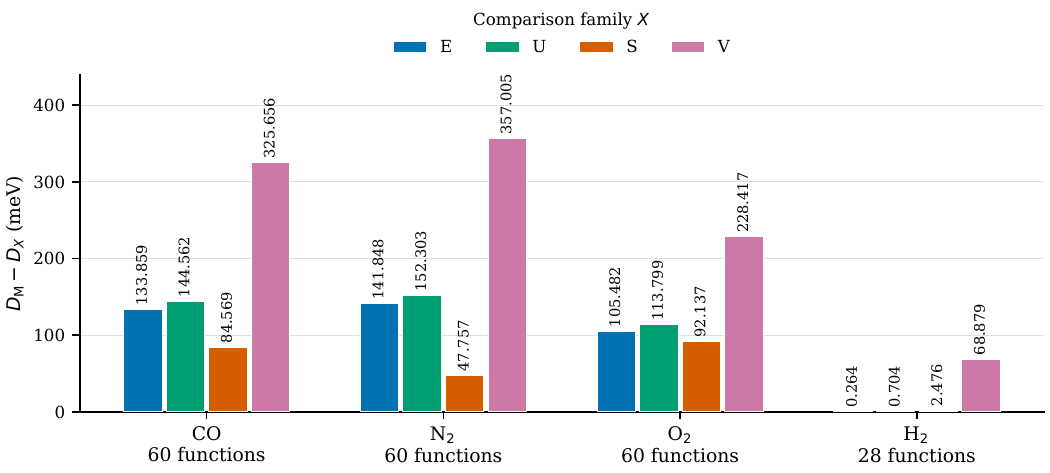}
\caption{Equal-size atomization-energy differences $D_{\rm M}-D_X$ (in meV) between the radial-moment basis M and the four equal-size atomic control families $X\in\{\mathrm{E,U,S,V}\}$ for the four diatomic molecules that pass the unpruned pre-SCF overlap check across all five families. Positive values indicate larger atomization energies in M. The calculations use 60 spatial functions for \ce{CO}, \ce{N2}, and \ce{O2}, and 28 for \ce{H2}. Complete results and total energies for all seven molecules are listed in Table~\ref{tab:equal-size} and Table~S8.}
\label{fig:equal-size}
\end{figure*}

To test whether solving the exact atomic Sternheimer response or using confined-atom virtual eigenstates improves molecular bonding over the simple closure moments $r^q u_{\mathrm{val}}$, Fig.~\ref{fig:equal-size} and Table~\ref{tab:equal-size} compare our level-2 moment basis (M) against the four equal-size atomic control families of Sec.~\ref{sec:computational}: atomic perturbation-energy optimization (E), $L^2$-compressed Sternheimer responses (U), the leading solved Sternheimer response (S), and the lowest projected virtual eigenfunction (V). All five families share the same occupied and level-1 orbitals, angular channel counts, and cutoff radii $r_c$.

\begin{table}[t]
\centering
\caption{Equal-size molecular atomization energies $D$ (in meV) across the radial-moment family M and the four atomic control families E, U, S, and V. Each atomization energy is referenced to the separated atoms of the same basis family. $N_{\rm bas}$ denotes the number of unpruned molecular spatial functions. Superscript O marks an unpruned basis stopped by the pre-SCF dimer overlap threshold; superscript H marks a calculation requiring a Hartree angular integration degree above 41.}
\label{tab:equal-size}
\begingroup\footnotesize
\setlength{\tabcolsep}{2.2pt}
\begin{tabular*}{\columnwidth}{@{\extracolsep{\fill}} lcrrrrr @{}}
\toprule
System & $N_{\rm bas}$ & M & E & U & S & V \\
\midrule
\ce{CO} & 60 & 12924.385 & 12790.527 & 12779.823 & 12839.816 & 12598.729 \\
\ce{N2} & 60 & 11379.024 & 11237.175 & 11226.721 & 11331.267 & 11022.019 \\
\ce{H2} & 28 & 4891.792 & 4891.528 & 4891.088 & 4889.316 & 4822.913 \\
\ce{O2} & 60 & 7620.362 & 7514.880 & 7506.563 & 7528.225 & 7391.946 \\
\ce{H2O} & 58 & ---$^{\rm O}$ & 11561.539 & ---$^{\rm O}$ & 11547.415 & 11413.992 \\
\ce{CH4} & 86 & ---$^{\rm O}$ & 19989.428 & 19986.774 & 20012.985 & 19884.865 \\
\ce{CO2} & 90 & ---$^{\rm O}$ & ---$^{\rm O}$ & ---$^{\rm O}$ & ---$^{\rm H}$ & ---$^{\rm H}$ \\
\bottomrule
\end{tabular*}
\endgroup
\end{table}

Across CO, $\text{N}_2$, and triplet $\text{O}_2$ (60 spatial functions each), the simple radial-moment basis M consistently yields larger atomization energies and lower molecular total energies than all four alternatives (Fig.~\ref{fig:equal-size} and Table~\ref{tab:equal-size}): it outperforms E by 105-142 meV, U by 114-152 meV, and S by 48-92 meV. Family V performs worst across all molecules, trailing M by 228-357 meV in the three heavy diatomics. For $\text{H}_2$ (28 functions), M, E, U, and S agree within 2.5 meV, whereas V remains 69 meV lower.

The reason why simple radial moments M outperform the atomic response optimum E in molecular bonding can be understood from their spatial distributions. In an isolated atom, maximizing the second-order perturbation energy weights the trial functions by the inverse excitation operator $(h_{l'}-\varepsilon_{\mathrm{val}})^{-1}$, which favors more compact radial variations near the atomic core (and thus reproduces the exact $4.5\bohr^3$ static dipole polarizability of isolated hydrogen). In a molecule, however, bond formation depends mainly on charge polarization in the region between neighboring nuclei. Since the simple powers $r^q u_{\mathrm{val}}$ place more radial weight in this interatomic bonding region than the energy-weighted atomic responses, M lowers the molecular total energies of \ce{CO}, \ce{N2}, and \ce{O2} much more effectively while leaving the separated-atom energies nearly unchanged (Table~S8).

This difference in radial extent also explains the pre-SCF overlap behavior across the polyatomic molecules in Table~\ref{tab:equal-size}. Since the functions in E, S, and V are pulled slightly closer to the nucleus than the radial moments in M, their unpruned overlap matrices remain above the dimer threshold in \ce{H2O} and \ce{CH4}, whereas the broader radial tails of M fall below the unpruned dimer check (in linear \ce{CO2}, M, E, and U stop at the overlap check while S and V require an angular integration degree above 41 for the Hartree expansion). Overall, functions optimized for isolated-atom perturbation energies are not optimal for chemical bonding: simple radial moments $r^q u_{\mathrm{val}}$ provide stronger bond stabilization, while any multi-center overlap redundancy in polyatomic molecules can be handled routinely by standard canonical orthogonalization.

\section{Conclusions}\label{sec:conclusions}

We have presented a systematic, atom-only hierarchy of NAO basis sets, implemented and validated in our in-house DFT code package ASPIRES. The construction follows a simple rule: starting from a smoothly confined spherical atom, the entire supplementary basis hierarchy is generated algebraically from orthogonalized radial moments $r^q u_{\mathrm{val}}$ of the outermost valence orbital, governed by a single integer level $k$ that expands both radial flexibility and angular momentum simultaneously. No empirical fitting to reference molecules or crystals is required. Whenever the parent valence shell is radially diffuse due to inner nodal structure, applying the exact same lowest-order moment rule ($r^q u_{\mathrm{in}}$) to the underlying occupied shell of the same angular momentum supplies compact inner-valence polarization functions without introducing extra parameters.

Benchmarks across periodic solids and molecules confirm the effectiveness of this direct construction. For periodic solids spanning light-element crystals and scalar-relativistic systems, the radial-moment basis, supplemented by compact inner-valence polarization functions for nodal valence shells, gives accurate equations of state and band structures. For molecules, the hierarchy stabilizes chemical bonding cleanly and outperforms equal-size radial functions optimized for isolated-atom perturbation responses. A discussion of fully relativistic spinor basis sets will be presented in future work.

More broadly, because the radial-moment hierarchy is defined algebraically for any integer $k$, the basis is not limited to fixed libraries and can be enlarged systematically with canonical orthogonalization to converge unoccupied states for methods such as $GW$.

\section*{Supplementary Material}
The supplementary material provides the confinement parameters and equation-of-state data for all periodic benchmarks (Sec.~1), the fixed-geometry valence-band comparisons across five diamond and zincblende semiconductor crystals (Sec.~2), and the radial density profiles for atomic silver together with the atomic and molecular total energies (Sec.~3).

\section*{Acknowledgments}
This work was supported by National Natural Science Foundation of China (Grant No. 12474057).

\section*{Data Availability Statement}
The data that support the findings of this study are available within the article and its supplementary material. Additional basis-set tables and test results are available from the authors upon reasonable request.

\section*{References}

\bibliography{refs}

@article{WoonDunning1993,
  author = {Woon, David E. and Dunning, Jr., Thom H.},
  title = {Gaussian basis sets for use in correlated molecular calculations. {III. The} atoms aluminum through argon},
  journal = {The Journal of Chemical Physics},
  volume = {98},
  number = {2},
  pages = {1358--1371},
  year = {1993},
  doi = {10.1063/1.464303}
}

@article{Sun2018,
  author = {Sun, Qiming and Berkelbach, Timothy C. and Blunt, Nick S. and Booth, George H. and Guo, Sheng and Li, Zhendong and Liu, Junzi and McClain, James D. and Sayfutyarova, Elvira R. and Sharma, Sandeep and Wouters, Sebastian and Chan, Garnet Kin-Lic},
  title = {{PySCF}: the {Python}-based simulations of chemistry framework},
  journal = {WIREs Computational Molecular Science},
  volume = {8},
  number = {1},
  pages = {e1340},
  year = {2018},
  doi = {10.1002/wcms.1340}
}

@article{Artacho1999,
  author = {Artacho, E. and S{\'{a}}nchez-Portal, D. and Ordej{\'{o}}n, P. and Garc{\'{i}}a, A. and Soler, J.M.},
  title = {Linear-Scaling ab-initio Calculations for Large and Complex Systems},
  journal = {physica status solidi (b)},
  volume = {215},
  number = {1},
  pages = {809--817},
  year = {1999},
  doi = {10.1002/(sici)1521-3951(199909)215:1<809::aid-pssb809>3.0.co;2-0}
}

@article{Baroni2001,
  author = {Baroni, Stefano and de Gironcoli, Stefano and Dal Corso, Andrea and Giannozzi, Paolo},
  title = {Phonons and related crystal properties from density-functional perturbation theory},
  journal = {Reviews of Modern Physics},
  volume = {73},
  number = {2},
  pages = {515--562},
  year = {2001},
  doi = {10.1103/revmodphys.73.515}
}

@article{Becke1988,
  author = {Becke, A. D.},
  title = {A multicenter numerical integration scheme for polyatomic molecules},
  journal = {The Journal of Chemical Physics},
  volume = {88},
  number = {4},
  pages = {2547--2553},
  year = {1988},
  doi = {10.1063/1.454033}
}

@article{Blum2009,
  author = {Blum, Volker and Gehrke, Ralf and Hanke, Felix and Havu, Paula and Havu, Ville and Ren, Xinguo and Reuter, Karsten and Scheffler, Matthias},
  title = {Ab initio molecular simulations with numeric atom-centered orbitals},
  journal = {Computer Physics Communications},
  volume = {180},
  number = {11},
  pages = {2175--2196},
  year = {2009},
  doi = {10.1016/j.cpc.2009.06.022}
}

@article{Dunning1989,
  author = {Dunning, Jr., Thom H.},
  title = {Gaussian basis sets for use in correlated molecular calculations. {I. The} atoms boron through neon and hydrogen},
  journal = {The Journal of Chemical Physics},
  volume = {90},
  number = {2},
  pages = {1007--1023},
  year = {1989},
  doi = {10.1063/1.456153}
}

@article{Junquera2001,
  author = {Junquera, Javier and Paz, {\'{O}}scar and S{\'{a}}nchez-Portal, Daniel and Artacho, Emilio},
  title = {Numerical atomic orbitals for linear-scaling calculations},
  journal = {Physical Review B},
  volume = {64},
  number = {23},
  pages = {235111},
  year = {2001},
  doi = {10.1103/physrevb.64.235111}
}

@article{KohnSham1965,
  author = {Kohn, W. and Sham, L. J.},
  title = {Self-Consistent Equations Including Exchange and Correlation Effects},
  journal = {Physical Review},
  volume = {140},
  number = {4A},
  pages = {A1133--A1138},
  year = {1965},
  doi = {10.1103/physrev.140.a1133}
}

@article{PerdewWang1992,
  author = {Perdew, John P. and Wang, Yue},
  title = {Accurate and simple analytic representation of the electron-gas correlation energy},
  journal = {Physical Review B},
  volume = {45},
  number = {23},
  pages = {13244--13249},
  year = {1992},
  doi = {10.1103/physrevb.45.13244}
}

@article{PerdewWang2018,
  author = {Perdew, John P. and Wang, Yue},
  title = {Erratum: Accurate and simple analytic representation of the electron-gas correlation energy {[Phys. Rev. B 45, 13244 (1992)]}},
  journal = {Physical Review B},
  volume = {98},
  number = {7},
  pages = {079904},
  year = {2018},
  doi = {10.1103/physrevb.98.079904}
}

@article{Sternheimer1954,
  author = {Sternheimer, R. M.},
  title = {Electronic Polarizabilities of Ions from the {Hartree-Fock} Wave Functions},
  journal = {Physical Review},
  volume = {96},
  number = {4},
  pages = {951--968},
  year = {1954},
  doi = {10.1103/physrev.96.951}
}

@article{Stratmann1996,
  author = {Stratmann, R.Eric and Scuseria, Gustavo E. and Frisch, Michael J.},
  title = {Achieving linear scaling in exchange-correlation density functional quadratures},
  journal = {Chemical Physics Letters},
  volume = {257},
  number = {3-4},
  pages = {213--223},
  year = {1996},
  doi = {10.1016/0009-2614(96)00600-8}
}

@article{Horn2015,
  author = {Horn, Paul R. and Head-Gordon, Martin},
  title = {Polarization contributions to intermolecular interactions revisited with fragment electric-field response functions},
  journal = {The Journal of Chemical Physics},
  volume = {143},
  number = {11},
  pages = {114111},
  year = {2015},
  doi = {10.1063/1.4930534}
}

@article{Laikov2019,
  author = {Laikov, Dimitri N.},
  title = {Atomic basis functions for molecular electronic structure calculations},
  journal = {Theoretical Chemistry Accounts},
  volume = {138},
  number = {3},
  pages = {40},
  year = {2019},
  doi = {10.1007/s00214-019-2432-3}
}

@article{HohenbergKohn1964,
  author = {Hohenberg, P. and Kohn, W.},
  title = {Inhomogeneous Electron Gas},
  journal = {Physical Review},
  volume = {136},
  number = {3B},
  pages = {B864--B871},
  year = {1964},
  doi = {10.1103/physrev.136.b864}
}

@article{Jensen2001,
  author = {Jensen, Frank},
  title = {Polarization consistent basis sets: Principles},
  journal = {The Journal of Chemical Physics},
  volume = {115},
  number = {20},
  pages = {9113--9125},
  year = {2001},
  doi = {10.1063/1.1413524}
}

@article{Sankey1989,
  author = {Sankey, Otto F. and Niklewski, David J.},
  title = {Ab initio multicenter tight-binding model for molecular-dynamics simulations and other applications in covalent systems},
  journal = {Physical Review B},
  volume = {40},
  number = {6},
  pages = {3979--3995},
  year = {1989},
  doi = {10.1103/physrevb.40.3979}
}

@article{Soler2002,
  author = {Soler, Jos{\'{e}} M and Artacho, Emilio and Gale, Julian D and Garc{\'{i}}a, Alberto and Junquera, Javier and Ordej{\'{o}}n, Pablo and S{\'{a}}nchez-Portal, Daniel},
  title = {The {SIESTA} method for ab initio order- {N} materials simulation},
  journal = {Journal of Physics: Condensed Matter},
  volume = {14},
  number = {11},
  pages = {2745--2779},
  year = {2002},
  doi = {10.1088/0953-8984/14/11/302}
}

@article{Anglada2002,
  author = {Anglada, Eduardo and M. Soler, Jos{\'{e}} and Junquera, Javier and Artacho, Emilio},
  title = {Systematic generation of finite-range atomic basis sets for linear-scaling calculations},
  journal = {Physical Review B},
  volume = {66},
  number = {20},
  pages = {205101},
  year = {2002},
  doi = {10.1103/physrevb.66.205101}
}

@article{Ozaki2003,
  author = {Ozaki, T.},
  title = {Variationally optimized atomic orbitals for large-scale electronic structures},
  journal = {Physical Review B},
  volume = {67},
  number = {15},
  pages = {155108},
  year = {2003},
  doi = {10.1103/physrevb.67.155108}
}

@article{OzakiKino2004,
  author = {Ozaki, T. and Kino, H.},
  title = {Numerical atomic basis orbitals from {H to Kr}},
  journal = {Physical Review B},
  volume = {69},
  number = {19},
  pages = {195113},
  year = {2004},
  doi = {10.1103/physrevb.69.195113}
}

@article{Chen2010,
  author = {Chen, Mohan and Guo, G-C and He, Lixin},
  title = {Systematically improvable optimized atomic basis sets for ab initio calculations},
  journal = {Journal of Physics: Condensed Matter},
  volume = {22},
  number = {44},
  pages = {445501},
  year = {2010},
  doi = {10.1088/0953-8984/22/44/445501}
}

@article{Lange2011,
  author = {Lange, Bj{\"{o}}rn and Freysoldt, Christoph and Neugebauer, J{\"{o}}rg},
  title = {Construction and performance of fully numerical optimum atomic basis sets},
  journal = {Physical Review B},
  volume = {84},
  number = {8},
  pages = {085101},
  year = {2011},
  doi = {10.1103/physrevb.84.085101}
}

@article{Havu2009,
  author = {Havu, V. and Blum, V. and Havu, P. and Scheffler, M.},
  title = {Efficient {$O(N)$} integration for all-electron electronic structure calculation using numeric basis functions},
  journal = {Journal of Computational Physics},
  volume = {228},
  number = {22},
  pages = {8367--8379},
  year = {2009},
  doi = {10.1016/j.jcp.2009.08.008}
}

@article{Lehtola2019,
  author = {Lehtola, Susi},
  title = {Curing basis set overcompleteness with pivoted {Cholesky} decompositions},
  journal = {The Journal of Chemical Physics},
  volume = {151},
  number = {24},
  pages = {241102},
  year = {2019},
  doi = {10.1063/1.5139948}
}

@article{Jensen2014,
  author = {Jensen, Frank},
  title = {Unifying General and Segmented Contracted Basis Sets. {Segmented} Polarization Consistent Basis Sets},
  journal = {Journal of Chemical Theory and Computation},
  volume = {10},
  number = {3},
  pages = {1074--1085},
  year = {2014},
  doi = {10.1021/ct401026a}
}

@article{Corsetti2013,
  author = {Corsetti, Fabiano and Fern{\'{a}}ndez-Serra, M-V and Soler, Jos{\'{e}} M and Artacho, Emilio},
  title = {Optimal finite-range atomic basis sets for liquid water and ice},
  journal = {Journal of Physics: Condensed Matter},
  volume = {25},
  number = {43},
  pages = {435504},
  year = {2013},
  doi = {10.1088/0953-8984/25/43/435504}
}

@article{Zhao2021,
  author = {Zhao, Rundong and Yu, Victor Wen-zhe and Zhang, Kimberly and Xiao, Yunlong and Zhang, Yong and Blum, Volker},
  title = {Quasi-four-component method with numeric atom-centered orbitals for relativistic density functional simulations of molecules and solids},
  journal = {Physical Review B},
  volume = {103},
  number = {24},
  pages = {245144},
  year = {2021},
  doi = {10.1103/physrevb.103.245144}
}

@article{Wang2026PRB,
  author = {Wang, Han and Pan, Zheng and Driessen, Sander and Zhao, Rundong},
  title = {Electron-only fully relativistic spin-polarized density functional theory for periodic systems},
  journal = {Phys. Rev. B},
  volume = {114},
  pages = {285116},
  year = {2026},
  doi = {10.1103/8j7n-z1zx},
  url = {https://doi.org/10.1103/8j7n-z1zx},
}

@article{WangZhao2026JPCL,
  author = {Wang, Han and Zhao, Rundong},
  title = {Direct All-Electron Relativistic Framework for Nuclear-Clock Field Shifts: {$^{229}$Th} in {CaF$_2$}},
  journal = {J. Phys. Chem. Lett.},
  volume = {17},
  pages = {12208},
  year = {2026},
  doi = {10.1021/acs.jpclett.6c02774},
  url = {https://doi.org/10.1021/acs.jpclett.6c02774},
}

@article{Perdew1996,
  author = {Perdew, John P. and Burke, Kieron and Ernzerhof, Matthias},
  title = {Generalized Gradient Approximation Made Simple},
  journal = {Physical Review Letters},
  volume = {77},
  number = {18},
  pages = {3865--3868},
  year = {1996},
  doi = {10.1103/PhysRevLett.77.3865}
}

@article{Birch1947,
  author = {Birch, Francis},
  title = {Finite Elastic Strain of Cubic Crystals},
  journal = {Physical Review},
  volume = {71},
  number = {11},
  pages = {809--824},
  year = {1947},
  doi = {10.1103/PhysRev.71.809}
}

@article{Lejaeghere2016,
  author = {Lejaeghere, Kurt and Bihlmayer, Gustav and Bj{\"o}rkman, Torbj{\"o}rn and Blaha, Peter and Bl{\"u}gel, Stefan and others},
  title = {Reproducibility in density functional theory calculations of solids},
  journal = {Science},
  volume = {351},
  number = {6280},
  pages = {aad3000},
  year = {2016},
  doi = {10.1126/science.aad3000}
}

@article{Bosoni2024,
  author = {Bosoni, Emanuele and Beal, Louis and Bercx, Marnik and Blaha, Peter and Bl{\"u}gel, Stefan and others},
  title = {How to verify the precision of density-functional-theory implementations via reproducible and universal workflows},
  journal = {Nature Reviews Physics},
  volume = {6},
  number = {1},
  pages = {45--58},
  year = {2024},
  doi = {10.1038/s42254-023-00655-3}
}

@article{vanLenthe1993,
  author = {van Lenthe, E. and Baerends, E. J. and Snijders, J. G.},
  title = {Relativistic regular two-component {Hamiltonians}},
  journal = {The Journal of Chemical Physics},
  volume = {99},
  number = {6},
  pages = {4597--4610},
  year = {1993},
  doi = {10.1063/1.466059}
}

@article{Delley1990,
  author = {Delley, B.},
  title = {An all-electron numerical method for solving the local density functional for polyatomic molecules},
  journal = {The Journal of Chemical Physics},
  volume = {92},
  number = {1},
  pages = {508--517},
  year = {1990},
  doi = {10.1063/1.458452}
}

@article{Koepernik1999,
  author = {Koepernik, Klaus and Eschrig, Helmut},
  title = {Full-potential nonorthogonal local-orbital minimum-basis band-structure scheme},
  journal = {Physical Review B},
  volume = {59},
  number = {3},
  pages = {1743--1757},
  year = {1999},
  doi = {10.1103/PhysRevB.59.1743}
}

@article{Larsen2009,
  author = {Larsen, Ask Hjorth and Vanin, Marco and Mortensen, Jens J{\o}rgen and Thygesen, Kristian S. and Jacobsen, Karsten W.},
  title = {Localized atomic basis set in the projector augmented wave method},
  journal = {Physical Review B},
  volume = {80},
  number = {19},
  pages = {195112},
  year = {2009},
  doi = {10.1103/PhysRevB.80.195112}
}

@article{Garcia2020,
  author = {Garc{\'{i}}a, Alberto and Papior, Nick and Akhtar, Arsalan and Artacho, Emilio and Blum, Volker and Bosoni, Emanuele and Brandimarte, Pedro and Brandbyge, Mads and Cerd{\'{a}}, J. I. and Corsetti, Fabiano and others},
  title = {{SIESTA}: Recent developments and applications},
  journal = {The Journal of Chemical Physics},
  volume = {152},
  number = {20},
  pages = {204108},
  year = {2020},
  doi = {10.1063/5.0005077}
}

@article{Lin2021,
  author = {Lin, Peize and Ren, Xinguo and He, Lixin},
  title = {Strategy for constructing compact numerical atomic orbital basis sets by incorporating the gradients of reference wavefunctions},
  journal = {Physical Review B},
  volume = {103},
  number = {23},
  pages = {235131},
  year = {2021},
  doi = {10.1103/PhysRevB.103.235131}
}
\end{document}